\documentclass[11pt]{article}
\usepackage{amsmath,amssymb,graphicx,booktabs,geometry}
\usepackage{array}
\usepackage{placeins}
\usepackage{authblk}

\usepackage{xr-hyper}
\usepackage[hidelinks]{hyperref}
\usepackage[numbers,sort]{natbib}
\graphicspath{{figures/}}
\title{What rivals share decides whether\\ they rise and fall together}
\author[1,2,$\ast$]{Toan Thang Nguyen}
\affil[1]{Hanoi University of Science and Technology (HUST), Hanoi, Vietnam}
\affil[2]{Center for Environmental Intelligence, VinUniversity, Hanoi, Vietnam}
\date{\small $^\ast$Author for correspondence: Toan Thang Nguyen}

\begin{document}
\maketitle

\begin{abstract}
Rivals such as firms, states, fishing fleets and pathogen strains draw their strength from populations, and their fortunes fluctuate.
Sometimes two rivals rise and fall together, and sometimes one gains while the other loses.
We ask which patterns of timing two rivals can show, what decides between them and whether real rivalries follow this decision.
In our model, two rivals take budgets from their followers and contest the total.
Rivals that obey the same rules fluctuate either exactly in step or exactly half a cycle apart.
The stronger of two modes, the sum and the difference of the rivals, decides the pattern.
A population that both rivals draw on limits their total and so favours alternation.
Shocks that hit both rivals, and a resource that both harvest, favour moving in step.
How fiercely the rivals compete matters much less.
We tested these predictions with public data and with predictions recorded in advance.
Influenza subtypes that infect the same people alternate, whereas fleets that fish one stock move in step.
Interstate rivals show no link in timing beyond that of states that are not rivals.
The timing of a rivalry therefore reveals what the rivals share.
\end{abstract}

\noindent\textbf{Keywords:} rivalry, synchrony, compensatory dynamics, evolutionary game theory, symmetry, influenza, fisheries, arms races

\section{Introduction}\label{sec:intro}
Many rivals draw their strength from the populations around them.
Fishing fleets harvest a common stock, and states raise the budgets of their arms races from their citizens~\cite{gordon1954,intriligator1984}.
Pathogen strains compete for the hosts whom they infect and later protect~\cite{gupta1998,gog2002}.
The strength of such rivals is not constant, because arms races intensify and relax over decades~\cite{glaser2000}.
Two rivals can then rise and fall together, or one can gain while the other loses.
Ecologists call the first pattern synchrony and the second compensatory dynamics~\cite{gonzalez2009}.

Shared environments are the best known cause of synchrony, because populations that experience the same weather fluctuate together without any contact~\cite{moran1953,bjornstad1999,liebhold2004}.
Dispersal and predation can also synchronize the cycles of separate populations~\cite{blasius1999,vasseur2009,ripa2000}.
Competition, in contrast, makes species alternate, because one species gains the space that the other loses~\cite{loreau2008}.
Synchrony between two populations also depends on the spatial scale of environmental correlation and of dispersal~\cite{lande1999}.
Compensatory dynamics are nevertheless rare in natural communities~\cite{houlahan2007}.
In diseases, two infections that compete for susceptible children can produce epidemics out of phase~\cite{rohani2003}.
These results concern species and pathogens, which do not choose how hard to compete.

Evolutionary game theory, in turn, studies agents that choose their strategies~\cite{maynard1973,taylor1978,hofbauer1998}.
Most of its models ask which strategy wins under fixed payoffs~\cite{nowak2004,nowak2006,szabo2007}.
A growing line of work lets the population or the environment change the game~\cite{hauert2006,gokhale2016,stewart2014}.
In such models the strategies and the environment can cycle together~\cite{weitz2016,tilman2020,chen2018}.
The state of the environment can also determine the next game~\cite{hilbe2018,kleshnina2023}.
Contest models describe how rivals divide a prize according to their effort~\cite{hirshleifer1989}.
These models rarely ask when two rivals rise and fall together.

Syntheses of synchrony likewise treat populations that do not choose how hard to compete~\cite{loreau2013}.
Measuring phase in records that are short and noisy is also difficult, so a test needs domains in which the shared element is known~\cite{cazelles2003,gouhier2014}.
We therefore ask which patterns of timing two rivals can show, what decides which pattern appears and whether real rivalries follow this decision.
As in models of rent seeking~\cite{hirshleifer1989}, the two rivals in our model contest the total of their budgets, and each rival takes its budget from its own followers.
As in the replicator dynamics of evolutionary game theory~\cite{taylor1978}, each rival adjusts its intensity in the direction that raises its payoff.

Our main contributions are as follows.
First, as the theory of symmetric systems implies~\cite{golubitsky2002}, two rivals that obey the same rules move either exactly in step or exactly half a cycle apart.
As in stochastic models of predators and prey~\cite{mckane2005}, we find from the linear response to noise that either the sum or the difference of the rivals dominates.
Second, as in communities of competing species~\cite{loreau2008}, sharing a population makes rivals alternate, whereas shocks that hit both rivals make them move in step.
Unlike those species, our rivals choose how hard to compete, yet the contest changes their timing much less than what they share.
As fishery economics expects for a common stock~\cite{gordon1954}, rivals that harvest one resource also move in step.
Third, we test these predictions with records written down in advance and with phase randomized surrogate data~\cite{theiler1992}.
As predicted, influenza subtypes alternate~\cite{ferguson2003,finkelman2007}, and fleets on one stock move in step.
Like aggregate arms spending in earlier studies~\cite{glaser2000}, interstate rivals show no link in timing beyond that of comparable pairs of states.

\section{Model and methods}\label{sec:model}
This section defines the rivals and their followers and the variant in which the rivals share a resource. It then describes how we measure timing in the model and in data.

\subsection{Two rivals and their followers}\label{sec:rivals}
\begin{figure}[t]
\centering
\includegraphics[width=\linewidth]{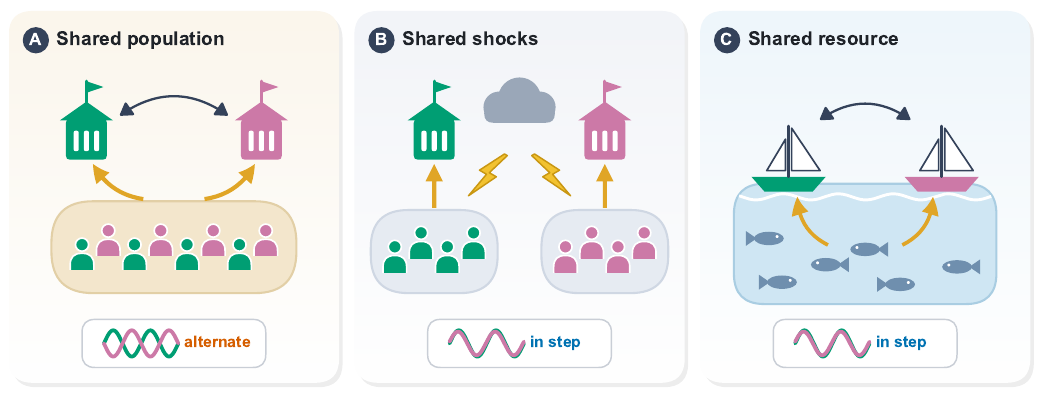}
\caption{\textbf{What two rivals share decides whether they alternate or move in step.}
In every panel, two rivals (green and pink) take budgets from their followers (gold arrows) and contest a larger share of the total (dark double arrow).
(A) The followers of both rivals grow within one common capacity (population sharing $\varphi=1$), as influenza subtypes infect the same people.
(B) Each group of followers has its own capacity ($\varphi=0$), and the same events hit both groups (correlation of shocks $\chi>0$), as world events hit rival states.
(C) Both rivals harvest one stock, as two national fleets fish one stock.
The small curves at the bottom show the timing that section~\ref{sec:results} derives for each case.}
\label{fig:model}
\end{figure}

Figure~\ref{fig:model} illustrates the model.
Two rivals each choose an intensity $x_i\in[0,1]$, where $i\in\{1,2\}$ indexes the rival.
The index $j$ denotes the other rival.
The intensity sets the share of a follower's resources that the rival takes,
\begin{equation}\label{eq:extraction}
e_i=e_L+(e_H-e_L)\,x_i ,
\end{equation}
where $e_L$ and $e_H$ are the shares taken at the lowest and at the highest intensity.
Rival $i$ has $n_i$ followers and a budget $B_i=e_in_i$.

The followers of each rival grow and are limited by crowding.
Crowding combines a part that both groups share and a part that each group bears alone,
\begin{equation}\label{eq:crowding}
c_i=\varphi\,(n_1+n_2)+(1-\varphi)\,2n_i ,
\end{equation}
where $\varphi\in[0,1]$ is population sharing.
When $\varphi=0$, each group has its own capacity of one half.
When $\varphi=1$, both groups grow within one capacity of one.
A follower of rival $i$ receives the payoff $u_i=1-e_i-\rho hx_j$, where $h$ is the harm that the other rival does to these followers.
The contest weight $\rho\in[0,1]$ scales every direct interaction between the rivals.
Followers switch to the rival that gives them the higher payoff by pairwise imitation~\cite{schlag1998,traulsen2006}.
The followers of rival $i$ therefore change as
\begin{equation}\label{eq:pop}
\dot n_i=n_i\bigl[r\,(1-c_i)-d_e\,e_i^2-\rho\,d_w\,x_1x_2\bigr]+\mu\,\frac{n_1n_2}{n_1+n_2}\,(u_i-u_j).
\end{equation}
Here $r$ is the growth rate, $d_e$ the loss of followers caused by extraction and $\mu$ the rate of switching. The loss $d_w$ hits both sides when both rivals act aggressively.

The rivals adjust their intensity by replicator dynamics~\cite{taylor1978,hofbauer1998},
\begin{equation}\label{eq:rival}
\dot x_i=x_i(1-x_i)\,\Delta_i ,
\end{equation}
where $\Delta_i$ is the gain in payoff from a higher intensity.
This gain is
\begin{equation}\label{eq:gain}
\Delta_i=\Bigl[V\Bigl(\rho\,s_i+\frac{1-\rho}{2}\Bigr)+\rho Lx_j\Bigr]\frac{\hat n_i}{\hat n_i+k}+\kappa\,(e_H-e_L)\,\hat n_i-c-c_qx_i .
\end{equation}
The first term is a contest~\cite{hirshleifer1989}.
In this contest, rival $i$ wins the share $s_i=\hat B_i/(\hat B_1+\hat B_2)$ of a prize $V$ and responds to the intensity of the other rival with retaliation $L$.
The factor $\hat n_i/(\hat n_i+k)$ makes a rival with few followers care less about the contest.
The second term is the direct gain from extraction, and the last two terms are a fixed cost $c$ and a cost $c_qx_i$ that rises with intensity.
The rivals see their followers with an information delay $\tau_I$, so that $\dot{\hat n}_i=(n_i-\hat n_i)/\tau_I$, and $\hat B_i=e_i\hat n_i$.
When $\tau_I=0$, $\hat n_i=n_i$.
Table~\ref{tab:symbols} lists the parameters.

\begin{table}[t]
\centering
\caption{Parameters of the model.}
\label{tab:symbols}
\small
\begin{tabular}{ll}
\toprule
Symbol & Meaning \\
\midrule
\multicolumn{2}{l}{\emph{What the rivals share}}\\
$\varphi$ & Population sharing, the part of crowding that both groups of followers share \\
$\chi$ & Correlation of shocks between the two groups of followers \\
\multicolumn{2}{l}{\emph{Followers}}\\
$r$ & Growth rate of followers \\
$e_L$, $e_H$ & Share of a follower's resources taken at the lowest and at the highest intensity \\
$d_e$ & Loss of followers caused by extraction \\
$h$ & Harm that a rival does to the followers of the other rival \\
$d_w$ & Loss of followers on both sides when both rivals act aggressively \\
$\mu$ & Rate at which followers switch to the other rival \\
\multicolumn{2}{l}{\emph{Rivals}}\\
$\rho$ & Contest weight, the weight of direct interactions between the rivals \\
$V$ & Prize that the rivals contest \\
$L$ & Retaliation, the response of a rival to the intensity of the other rival \\
$k$ & Number of followers at which a rival cares half as much about the contest \\
$\kappa$ & Direct gain from extraction \\
$c$, $c_q$ & Fixed cost and rise of the marginal cost of intensity \\
$\tau_I$ & Information delay with which a rival sees its followers \\
\multicolumn{2}{l}{\emph{Noise}}\\
$\sigma$, $\sigma_x$ & Size of shocks to followers and of noise in the decisions of the rivals \\
\bottomrule
\end{tabular}
\end{table}

Random shocks keep the rivals fluctuating around a stable state.
Each group of followers receives shocks of size $\sigma n_i$, and the shocks to the two groups have correlation $\chi$.
The decisions of the rivals receive independent noise of size $\sigma_xx_i(1-x_i)$.
We observe each rival through the logarithm of its budget, as one would observe the spending of a state or the catch of a fleet.

\subsection{Rivals that share a resource}\label{sec:resource}
In the second variant both rivals harvest one stock $N$, as two fleets fish one stock of fish.
The stock grows logistically and loses $d_e(e_1^2+e_2^2)/2$ per unit to harvest.
Each rival takes the catch $C_i=e_iN$ and contests the share $C_i/(C_1+C_2)$ in equation~(\ref{eq:gain}).
Shocks hit the stock, which both rivals harvest.
Section~\ref{S-sec:general} of the electronic supplementary material (ESM) gives the equations of both variants.

\subsection{Measuring timing}\label{sec:timing}
Near a stable state the model is approximately linear.
The deviations $z$ from that state follow
\begin{equation}\label{eq:lna}
\mathrm{d}z=Jz\,\mathrm{d}t+B\,\mathrm{d}W ,
\end{equation}
where $J$ is the Jacobian matrix, $B$ scales the shocks and $W$ is a vector of independent Wiener processes~\cite{vankampen2007,mckane2005}.
The observed quantities $y_1$ and $y_2$ are linear in $z$.
Their cross spectral density $S_{12}(\omega)$ gives the phase lag at frequency $\omega$ as its argument.
A lag of $0^\circ$ means that the rivals move in step, and a lag of $180^\circ$ means that they are half a cycle apart.
We also compute the correlation between $y_1$ and $y_2$ at the same time from the stationary covariance matrix.
We say that the rivals alternate when this correlation is negative.

The minimal model keeps only the two groups of followers and fixes the intensities of the rivals.
Its Jacobian at the symmetric state is
\begin{equation}\label{eq:minimal}
J=-a\begin{pmatrix}2-\varphi&\varphi\\ \varphi&2-\varphi\end{pmatrix},
\end{equation}
where $a$ is the growth rate times the number of followers in each group at rest.
Its shocks have the covariance matrix proportional to $\bigl(\begin{smallmatrix}1&\chi\\ \chi&1\end{smallmatrix}\bigr)$.

To explore the full model we drew 3,000 parameter settings with a Latin hypercube~\cite{mckay1979}.
The sample covered the thirteen parameters $\varphi$, $\chi$, $\mu$, $\rho$, $V$, $L$, $h$, $d_w$, $c$, $c_q$, $\tau_I$, $\kappa$ and the ratio $\sigma_x/\sigma$.
Each parameter was drawn uniformly over a fixed range, and $c_q$ was drawn uniformly on a logarithmic scale.
Of the 3,000 settings, 2,236 had a stable state with both rivals active.
The shared resource variant was explored in the same way with 3,000 settings, of which 1,524 were stable.
Table~\ref{S-tab:sweep} of the ESM lists the ranges and the values of the remaining parameters.

\subsection{Data and tests}\label{sec:data}
We used one public dataset for each kind of sharing.
Influenza A subtypes H1 and H3 infect the same people, and infection with one subtype gives partial protection against the other~\cite{ferguson2003,goldstein2011}.
We used WHO FluNet surveillance and computed the share of tested samples positive for each subtype in each season and country.
Two national fleets that fish one stock share a resource.
For each combination of species and fishing area in the ICES historical catches from 1950 to 2010, we took the two countries with the largest catches.
Interstate rivals draw on separate populations.
We used the military expenditure of 59 strategic rivalries~\cite{thompson2022} from the Correlates of War data~\cite{singer1972}.
Each rivalry was matched with ten pairs of states that were never rivals over the same years.

We estimated the phase of each series with the Hilbert transform after a logarithm, removal of the trend and a bandpass filter around the dominant period~\cite{pikovsky2001,cazelles2003}.
The lag between two series is the circular mean of their phase difference.
The lynx and hare records of the Hudson's Bay Company~\cite{elton1942} served as a positive control for this method.
Before each analysis we wrote down the prediction, the selection rule and the controls in a dated record.
Section~\ref{S-sec:prereg} of the ESM lists every test in this record with its outcome, including the tests that failed.

The model and the measurements are now defined, and section~\ref{sec:results} applies them to the three questions.

\section{Results}\label{sec:results}
The three parts of this section find the possible patterns of timing, identify what selects one of them and compare the selection with data.

\subsection{Rivals that obey the same rules move in step or alternate}\label{sec:modes}
\begin{figure}[t]
\centering
\includegraphics[width=\linewidth]{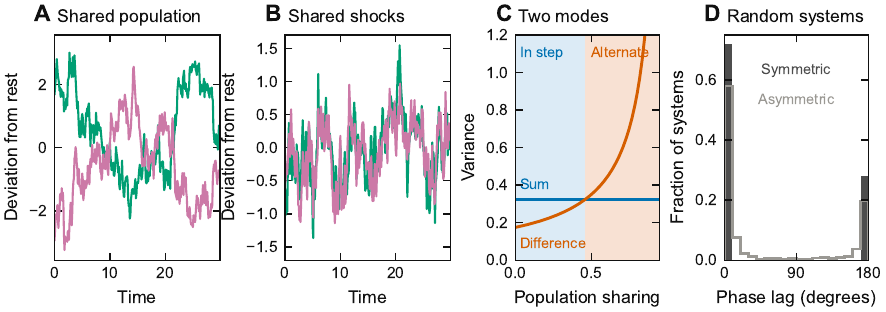}
\caption{\textbf{Symmetric rivals fluctuate either in step or half a cycle apart.}
(A) Simulated deviations of two rivals (green and pink) that share most of a population ($\varphi=0.9$, $\chi=0.1$).
(B) The same for two rivals with separate capacities whose shocks are largely common ($\varphi=0$, $\chi=0.7$).
(C) Variance of the sum (blue) and of the difference (vermillion) of the two groups in the minimal model, against population sharing ($\chi=0.3$).
The shaded regions show where the rivals move in step (blue) and where they alternate (vermillion).
(D) Phase lag between the two sides in 2,000 random linear systems whose rules are unchanged when the sides are swapped (bars) and in the same systems after one side is perturbed (line).
Panels A to C use the minimal model with $a=1$; ESM section~\ref{S-sec:params} gives the details of panel D.}
\label{fig:modes}
\end{figure}

Figure~\ref{fig:modes} shows two rivals that share most of a population (panel A) and two rivals whose followers are hit by largely common shocks (panel B).
We observe that the first pair alternates, whereas the second pair moves together.
The two pairs differ only in what they share.

The reason is a property of symmetry.
Suppose that the two rivals obey the same rules, so that the model does not change when the rivals swap places.
We prove that their phase lag is then either exactly $0^\circ$ or exactly $180^\circ$ at every frequency (ESM, Proposition~\ref{S-prop:mode}).
This holds for any number of variables per rival and for variables that both rivals share, such as a common stock.
The proof splits the fluctuations into the sum of the two rivals and their difference.
The rivals move in step when the sum fluctuates more strongly, and they alternate when the difference does (ESM, equation~(\ref{S-eq:sumdiff})).
This split is a general consequence of symmetry~\cite{golubitsky2002}.

Figure~\ref{fig:modes}C shows the two modes in the minimal model.
We observe that the variance of the sum stays fixed, whereas the variance of the difference grows with population sharing.
When the difference becomes the larger of the two, the rivals switch from moving in step to alternating.
Intuitively, a shared capacity restores the total of the two groups quickly but leaves their split free to wander.
The difference then carries most of the fluctuations, so that a gain of one group goes with a loss of the other.
Common shocks act in the opposite way, because they enter the sum and cancel in the difference.

Figure~\ref{fig:modes}D checks the result in 2,000 random symmetric linear systems.
In all of them the lag is $0^\circ$ or $180^\circ$ to numerical precision.
After one side is perturbed, about three quarters of the systems show lags that differ from both values by more than one degree.
The lag also took one of the two values at 250 random stable settings of the full model and at every stable setting of the shared resource variant (ESM, table~\ref{S-tab:checks}).
Symmetric rivals therefore show only two patterns of timing, and section~\ref{sec:select} asks which of them appears.

\subsection{What the rivals share decides the pattern}\label{sec:select}
\begin{figure}[t]
\centering
\includegraphics[width=\linewidth]{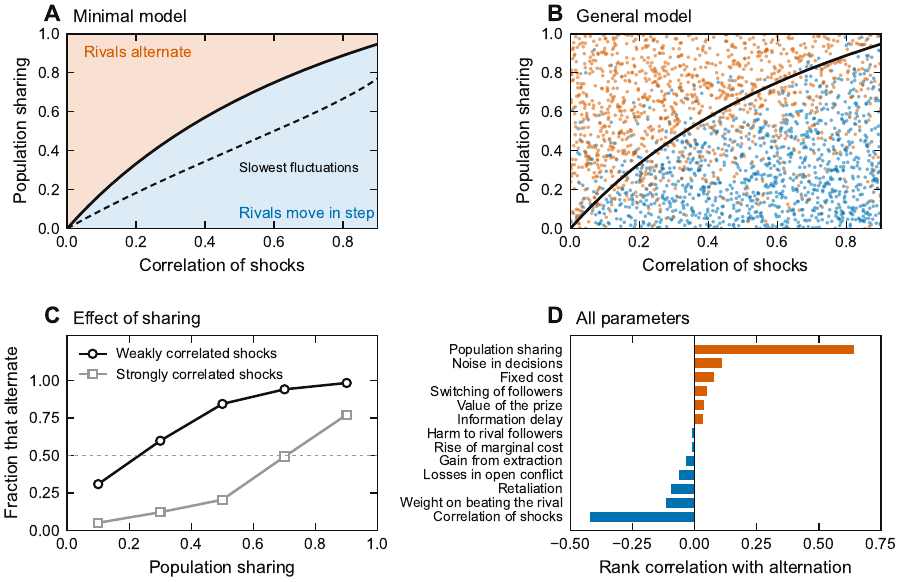}
\caption{\textbf{Population sharing makes rivals alternate, whereas correlated shocks make them move in step.}
(A) Pattern of timing in the minimal model against the correlation of shocks $\chi$ and population sharing $\varphi$.
The solid line is the threshold for the correlation at equal times, and the dashed line is the threshold for the slowest fluctuations.
(B) Parameter settings of the full model in which the rivals alternate (vermillion) or move in step (blue), with the threshold of the minimal model (line).
(C) Fraction of settings in which the rivals alternate, against population sharing, for weakly correlated shocks ($\chi<0.3$) and strongly correlated shocks ($\chi\ge0.6$).
(D) Rank correlation between each parameter and the tendency to alternate, measured as minus the correlation of the rivals at equal times.
Panels B to D use the 2,236 stable settings of a Latin hypercube sample of 3,000 settings over thirteen parameters (ESM, table~\ref{S-tab:sweep}).}
\label{fig:boundary}
\end{figure}

Figure~\ref{fig:boundary}A shows the pattern in the minimal model as a function of the correlation of shocks and of population sharing.
We observe that the rivals alternate above a threshold of sharing and move in step below it.
This threshold rises with the correlation of shocks.
Intuitively, sharing a population reduces how fast the difference between the groups returns to rest, which enlarges the difference mode.
Correlated shocks feed the sum mode and starve the difference mode.
The ESM derives the threshold for the correlation at equal times in closed form (equation~(\ref{S-eq:boundary})).
At each single frequency the condition differs (equation~(\ref{S-eq:freq})).
The slowest fluctuations alternate at a lower threshold (dashed line), whereas the fastest move in step whenever the shocks are correlated at all.

Figure~\ref{fig:boundary}B places the 2,236 stable settings of the full model on the same axes.
We observe that the threshold of the minimal model separates the two patterns in about four out of five settings, against one in two by chance.
The full model adds the contest, retaliation, switching of followers, harm, open conflict and delays to sharing and shocks.
These additions blur the threshold but do not move it.
Figure~\ref{fig:boundary}C shows that the fraction of settings in which the rivals alternate rises steadily with population sharing.
With weakly correlated shocks most settings alternate once the groups share half of their capacity.
With strongly correlated shocks the same fraction requires much more sharing.

Figure~\ref{fig:boundary}D ranks all thirteen parameters by their association with alternation.
We observe that population sharing has by far the strongest association and the correlation of shocks the second strongest.
The contest weight, retaliation and losses in open conflict favour moving in step only weakly.
Intuitively, a contest moves resources from one rival to the other and so acts only on their difference (ESM, corollary~\ref{S-cor:modes}).
It can either damp or enlarge this difference, so its net effect on timing is small.
The contest weight also scales the losses in open conflict, which hit both sides at once and so favour moving in step.
Switching of followers favours alternation slightly, because a follower who leaves one rival joins the other.
How hard the rivals compete therefore matters much less for their timing than what they share.

The shared resource variant gives the opposite prediction.
Two rivals that harvest one stock observe the same stock, and a shared variable enters only the sum mode (ESM, corollary~\ref{S-cor:modes}).
In nearly all stable settings of this variant the two catches move in step (ESM, figure~\ref{S-fig:pool}).
The model therefore predicts alternation for rivals that share a population and moving in step for rivals that share shocks or a resource, which section~\ref{sec:data_results} tests.

\subsection{Real rivalries follow the prediction where they share something}\label{sec:data_results}
\begin{figure}[t]
\centering
\includegraphics[width=\linewidth]{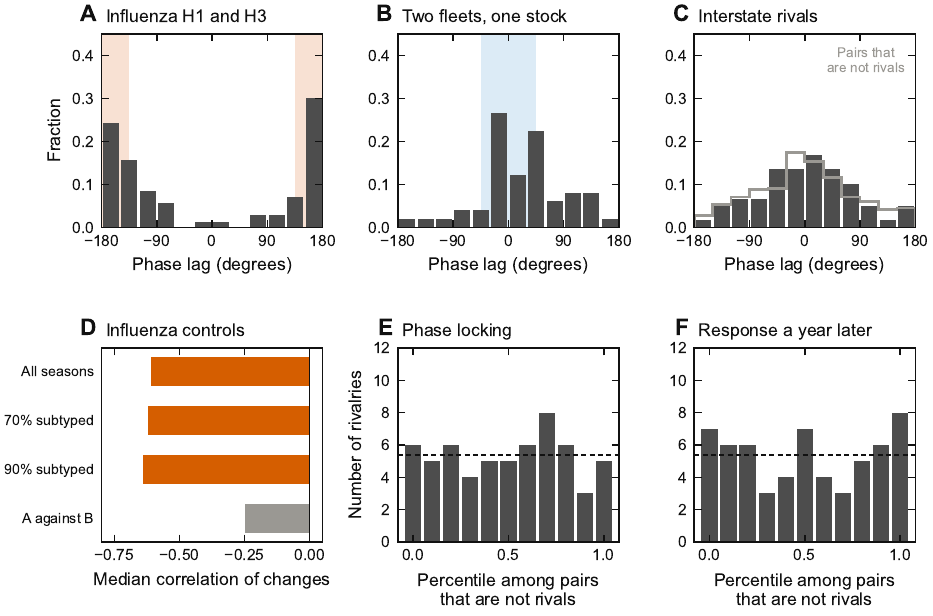}
\caption{\textbf{Influenza subtypes alternate and fleets on one stock move in step, whereas interstate rivals show no specific timing.}
(A) Phase lag between the share of samples positive for influenza H1 and for H3, by country (WHO FluNet; 70 countries with at least 16 consecutive seasons).
(B) Phase lag between the catches of the two largest national fleets on the same stock (ICES, 1950 to 2010; 49 combinations of species and area).
(C) Phase lag between the military expenditure of strategic rivals (bars; 59 rivalries) and of matched pairs of states that are not rivals (line; 590 pairs).
Shaded regions mark lags within $45^\circ$ of the prediction.
(D) Median correlation between the changes from one season to the next in the positivity of the two subtypes, for all seasons (120 countries), for seasons in which at least 70\% (92 countries) or 90\% (73 countries) of influenza A samples were subtyped, and between influenza A and B (126 countries).
(E) Percentile of the phase locking of each rivalry among its ten matched pairs.
(F) Percentile of the response of each rivalry to the spending of the other side one year earlier.
Dashed lines in E and F show the counts expected if rivals did not differ from the matched pairs.}
\label{fig:evidence}
\end{figure}

Figures~\ref{fig:evidence}A to C show the phase lag between two rivals in three domains.
Each domain was chosen because the shared element is known.
The method recovered the known lag between lynx and hare in the positive control, and a shuffled control gave no lag (ESM, table~\ref{S-tab:prereg}).

Influenza subtypes H1 and H3 share their hosts, and the model predicts that they alternate.
Figure~\ref{fig:evidence}A shows that they do.
We observe that the lags cluster near half a cycle and that almost no country shows subtypes in step. The average lag across countries is $-170^\circ$.
Figure~\ref{fig:evidence}D shows that the changes from one season to the next go in opposite directions in most countries.
This pattern stays the same in seasons in which laboratories subtyped nearly all positive samples, so it does not come from incomplete subtyping.
Influenza A and B, which protect less against each other, alternate much more weakly.
Intuitively, a season dominated by one subtype leaves the hosts protected against the other subtype, whose turn then comes in a later season.

Fleets that fish the same stock share a resource, and the model predicts that they move in step.
Figure~\ref{fig:evidence}B shows that nearly half of the pairs lie within an eighth of a cycle of moving in step.
This is about twice the share expected by chance ($P=0.0007$, one sided binomial test).
Pairs of fleets drawn from different stocks show no such clustering.
The result also holds before 1983, when the European common fisheries policy began to fix national shares of the catch (ESM, figure~\ref{S-fig:pre1983}).
Moving in step is expected of two fleets that follow one stock.
Its value as a test lies in the contrast with influenza, because the same threshold predicts opposite timing for the two kinds of sharing.

Interstate rivals raise budgets from separate populations, and the model predicts no timing beyond what other states share.
Figure~\ref{fig:evidence}C shows that the lags of rivals and of matched pairs that are not rivals have similar distributions.
Figure~\ref{fig:evidence}E shows that the phase locking of rivals is no stronger than that of their matched pairs.
Figure~\ref{fig:evidence}F shows that rivals do not respond more strongly to the spending of the other side in the previous year either.
This null result cannot confirm the threshold by itself.
It does show that rivalry alone does not link the timing of rivals, which agrees with the weak effect of the contest in the model.

Two predictions in the record failed or gave no signal (ESM, table~\ref{S-tab:prereg}).
The catches of Iceland and Britain on the cod stock off Iceland from 1950 to 1975 moved in step, although we had predicted alternation.
In this case we had wrongly treated the two fleets as competitors for a population, whereas they harvested one stock.
The military expenditure of the United States and the Soviet Union showed no significant lag.
In both domains where the shared element is clear, the timing of the rivals followed the direction that the threshold predicts.

\section{Discussion}\label{sec:discussion}
We asked when two rivals that draw on populations rise and fall together.
We studied this question with a model of two rivals that take budgets from their followers and contest the total, and with data from three domains.
We now take up the three questions again in the same order.

First, symmetric rivals have only two patterns of timing, and the stronger of two modes selects between them.
This result is a property of symmetry and does not depend on the details of the model~\cite{golubitsky2002}.
It agrees with the common description of similar populations as either synchronous or compensatory~\cite{gonzalez2009,houlahan2007}.
It also gives a simple diagnostic, because comparing the variance of the sum of two series with the variance of their difference reveals which mode dominates~\cite{gouhier2014}.
Small differences between the rivals move the lag away from the two values only in proportion to the difference.
Larger differences, such as a dominant and a weak rival, require a separate analysis.

Second, what the rivals share decides the pattern, and the contest between them matters little.
This agrees with ecological theory, in which environmental correlation drives synchrony and competition drives compensation~\cite{loreau2008,lande1999}.
In the present model, however, the rivals also choose their intensity strategically.
One could expect that a fierce contest makes rivals alternate, because one rival wins what the other loses~\cite{hirshleifer1989}.
The model shows instead that a contest can both damp and enlarge the difference between the rivals, so that its effects largely cancel.
Sharing acts more consistently, because a shared population constrains the total and leaves the split free.
For models of evolutionary games with environmental feedback~\cite{weitz2016,tilman2020}, this means that the timing of coupled players carries information about their shared environment rather than about their payoffs.

Third, data from two domains with a known shared element followed the predicted direction.
Influenza subtypes alternate, as earlier studies of strain interference suggest~\cite{ferguson2003,rohani2003,finkelman2007}.
Fleets on one stock move in step, as fishery economics expects for a common resource~\cite{gordon1954}.
Interstate rivals showed no specific timing, which matches the long difficulty of detecting arms races in aggregate spending~\cite{intriligator1984,glaser2000}.
The failed prediction for the cod fleets shows that the threshold is only as good as the classification of what the rivals share.

This study has limits.
The exact results hold for rivals that obey the same rules~\cite{golubitsky2002}, and real rivals differ in size and in strategy.
The full model was explored near stable states with a linear approximation~\cite{vankampen2007}, which ignores large cycles.
The threshold uses the correlation at equal times, whereas the phase measured in data refers to the dominant frequency.
The two measures agreed in most settings of the model but not in all (ESM, section~\ref{S-sec:checks}).
Each domain was tested with one dataset, and the record of predictions was kept by the author rather than deposited with a public registry.
Further domains in which the shared element is known would test the threshold more strongly. Diseases whose synchrony differs although they spread in the same cities offer one such test~\cite{rohani1999}.

Rivals that share a population take turns, whereas rivals that share shocks or a resource rise and fall together.
The timing of a rivalry can therefore reveal what the rivals share, even where their strategies cannot be observed.

\FloatBarrier

\section*{Ethics}
This work did not require ethical approval from a human subject or animal welfare committee.

\section*{Data accessibility}
All data are publicly available from WHO FluNet, the ICES historical nominal catches, the Correlates of War project, the strategic rivalry dataset~\cite{thompson2022} and the Hudson's Bay Company records~\cite{elton1942}.
Section~\ref{S-sec:registry} of the ESM lists the exact files with their checksums.
The code used for this study is available from the author on reasonable request.

\section*{Declaration of AI use}
An AI assistant based on a large language model (Claude, Anthropic) was used to help write and edit the text and to help write and check the analysis code.
The author designed the study, checked every analysis and result, and takes full responsibility for the content.

\section*{Authors' contributions}
T.T.N.: conceptualization, data curation, formal analysis, investigation, methodology, software, visualization, writing (original draft), writing (review and editing).

\section*{Conflict of interest declaration}
I declare I have no competing interests.

\section*{Funding}
This work received no specific funding.

\bibliographystyle{unsrtnat}
\bibliography{refs}

\end{document}